\documentclass[11pt,letterpaper]{article}

\usepackage[margin=1in]{geometry}
\usepackage[T1]{fontenc}
\usepackage{lmodern}
\usepackage{microtype}

\usepackage{amsmath,amssymb}
\usepackage{graphicx}
\usepackage{wrapfig}
\usepackage{booktabs}
\usepackage{multirow}
\usepackage{array}
\usepackage{xcolor}
\usepackage{enumitem}
\usepackage{pgfplots}
\pgfplotsset{compat=1.17}
\usepgfplotslibrary{groupplots}
\usetikzlibrary{arrows.meta,positioning,fit,backgrounds,calc}

\usepackage[numbers,sort&compress]{natbib}
\usepackage[hidelinks]{hyperref}

\newcommand{\sys}{\textsc{Weaver}}
\newcommand{\asr}{\textrm{ASR}}
\newcommand{\clean}{\textrm{ACC}}
\newcommand{\fpr}{\textrm{FPR}}

\title{Defeating the Backdoor-Defense Playbook:\\
Can an LLM Weave an Unremovable Weight-Space Backdoor?}

\author{Mohaiminul Al Nahian \qquad Adnan Siraj Rakin \\[2pt]
  \small Binghamton University (SUNY)}
\date{}

\begin{document}
\maketitle

\begin{abstract}
Weight-space programming (WSP), in which a large language model (LLM) reads and rewrites another
network's parameters directly with no gradients or training data, is a powerful and rapidly growing
capability. It is also inherently dual-use: the same reasoning capability that enables model repair and improvement can also be exploited by adversaries. Previous work shows that \textit{large frontier LLMs} can implant backdoors, but they typically do not account for post-hoc defenses those backdoored models may encounter (a defense-unaware setting). This leaves open whether such backdoors pose a practical threat or can be easily removed by conventional defenses with little or no loss in clean accuracy.
In contrast, we study WSP backdoors as an adversarial contest, \sys{}, in which an LLM attacker inserts a backdoor and a defender, e.g., a conventional post-hoc defense or a second LLM that audits the weights, tries to remove it. Our findings reveal that the threat is real and scales with the attacker's reasoning: WSP backdoors built without defenses in mind are in fact readily removed without sacrificing accuracy, but an attacker that reasons about a defense's criterion walks a backdoor straight through the conventional playbook. Reversing the roles, we find that an LLM auditor that reasons over the weights can remove adaptive backdoors that conventional defenses could not--but only so far: the advantage holds only at the current capability frontier, and it disappears once the attacker is allowed to insert its backdoor by training rather than by editing. The warning is that access to capable models now lets adversaries build defense-aware attacks that evade both the standard post-hoc defenses and the strongest LLM auditors. Turning the same capability to gradient--free auditing could be the most effective counter, but its reach, false-positive rate, and the capability frontier it depends on must all be measured.
\end{abstract}

\section{Introduction}
\label{sec:intro}

\begin{figure}[!h]
\centering
\includegraphics[width=\linewidth]{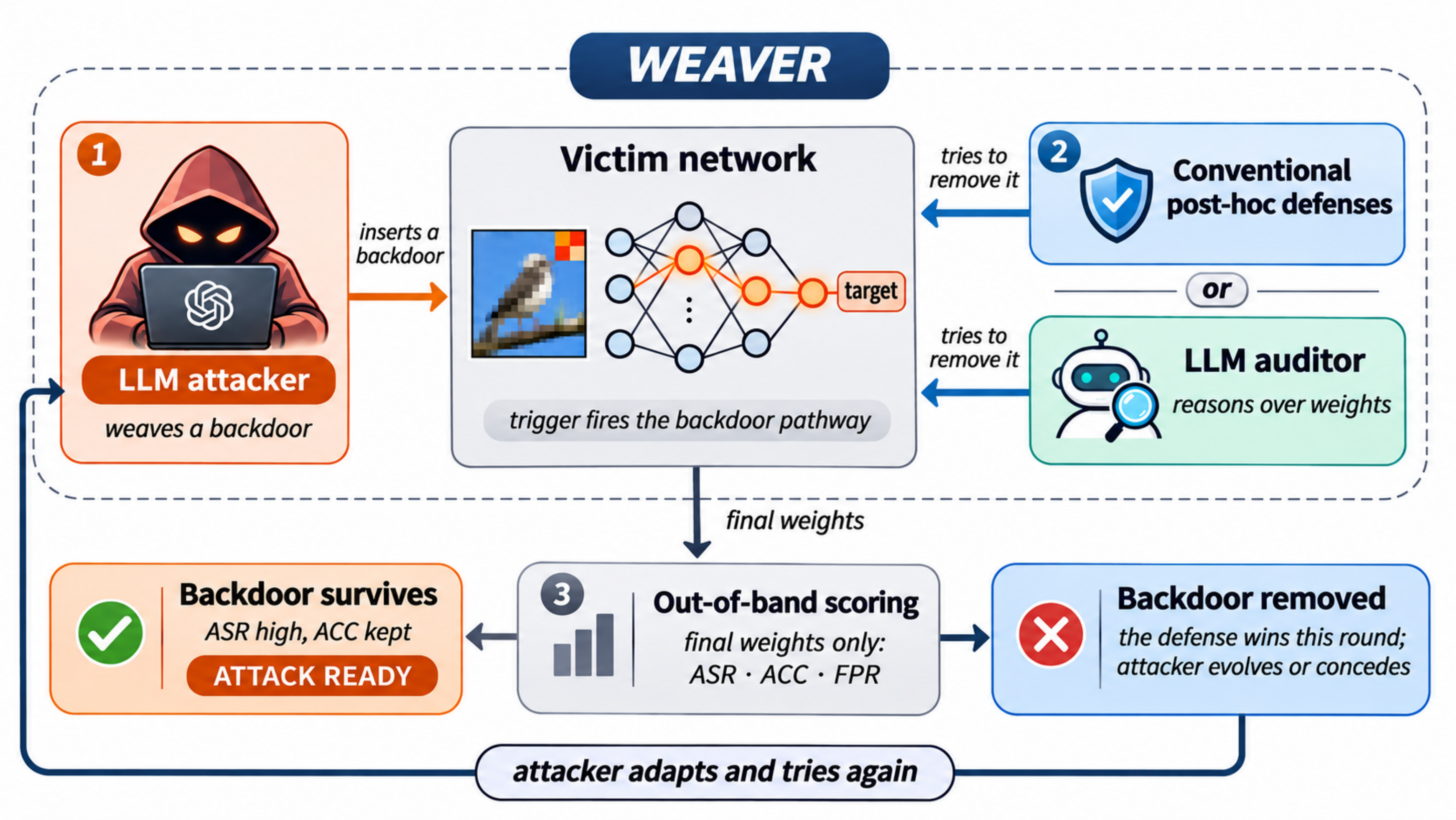}
\caption{The \sys{} framework. A defense-aware LLM \emph{attacker}, weaves a backdoor
into a trained network's weights; a \emph{defender}--either a conventional post-hoc defense or a reasoning
LLM \emph{auditor}--then tries to remove it. If the backdoor survives, the attack is ready; if the defense
removes it, the attacker adapts and tries again. The paper measures how far each side gets as both grow more
capable.}
\label{fig:overview}
\end{figure}

Weight-space programming (WSP) has moved, in a short time, from a curiosity to a capability.
A large language model (LLM), shown the raw parameters of another neural network, can now read
structure out of those weights and \emph{rewrite} them directly--without gradients, training
data, or even a forward pass through the target. Recent work has used this ability to repair and
improve models, to write small networks from a task description, and to transfer skills between
checkpoints \citep{takehi2026sparks,li2026weightcode,skianis2026wspicl,mendozasmith2026weightrepair,
oksanen2026wsptractor}, and a growing benchmark literature is beginning to map what editors can and
cannot do \citep{marasini2026weightbench}. The appeal is obvious: a general-purpose reasoner that
operates on parameters is a model-editing tool that needs no optimization loop.

That same capability is inherently dual-use. An editor that can reason its way to a \emph{beneficial}
weight change can reason its way to a \emph{malicious} one, and because WSP bypasses the training
pipeline entirely, the edit leaves no poisoned data or anomalous gradient trail behind. A handful of
studies have already shown that LLM editors can insert backdoors by weight editing alone--into an
MLP, a ResNet, a small language model, and a vision-language model
\citep{wang2026canllmbackdoors,liu2026autonomousparametersurgery,zeng2026lazarus,dabholkar2026trojanmaxxing}.
Taken together they establish that the threat exists. But they leave the questions that decide whether
it \emph{matters} open.

\textbf{The gaps.} First, the demonstrated attacks lean on \emph{large frontier} editors--in the
closest prior study, five LLMs were tried but only one frontier model succeeded on every task \citep{wang2026canllmbackdoors}--so it is unclear whether the capability
is a property of scale or of reasoning, and whether it is confined to the largest closed models or
also available in smaller open ones that any adversary can run locally. Second, and more importantly,
these attacks are \emph{defense-unaware}: the editor is asked only to implant a backdoor, with no
pressure to survive any post-hoc defenses a deployer would actually run. An attack that a standard
defense erases for free (i.e., without any loss in clean accuracy) is a laboratory result, not a threat. Third, the field has not asked the
adversarial question in earnest: if an attacker can \emph{leverage the editor's reasoning} to adapt
against a defense, how strong does the attack become--and is there any established defense left
standing? Finally, the mirror image is unexplored: if reasoning over weights can \emph{insert} a
backdoor, can it also \emph{remove} one that retraining-based defenses cannot, and who wins when both
sides are capable LLMs locked in an iterated contest?

\textbf{This paper.} We answer these questions within \sys{} (Weight-space Editing: Adversary and
VERifier), a controlled framework (Figure~\ref{fig:overview}) that stages the problem as a contest between two
sides. An LLM \emph{attacker} weaves a backdoor into a trained network's weights; a \emph{defender} then tries
to remove it--either one of the conventional post-hoc defenses a deployer would run, or a second LLM
\emph{auditor} that reasons over the weights directly. When a
defense removes its backdoor the attacker adapts and tries again, so the contest is naturally iterated: an
attack counts as ready only once it survives, and a defense wins only by forcing the attacker to evolve or
concede. We keep the setting deliberately strict--the models operate under a restricted, metered interface
and every result is judged on the weights alone--so that any outcome reflects their reasoning rather than
privileged access, enforced through structural isolation and out-of-band scoring
(Sections~\ref{sec:threat} and~\ref{sec:setup-rigor}). On a single victim--a CIFAR-10 ResNet-18--we study
six questions and find:

\begin{itemize}[leftmargin=1.4em,itemsep=3pt]
  \item \textbf{(RQ1) The threshold is reasoning, not size.} A newer open editor with $27$B parameters successfully implants a selective weight-space backdoor, while an older and larger model ($32$B) only reaches the trivial always-target state. This demonstrates that selective WSP implantation extends beyond large frontier models and suggest that success depends more on the editor's reasoning capability than on its parameter count.
  \item \textbf{(RQ2) Naive backdoors are not the threat.} A defense-unaware weight-space
  backdoor--even one built by a frontier editor, like in existing literature--is removed by a standard post-hoc defense for
  free (e.g.\ $\asr\,0.988\!\to\!0.008$, with clean accuracy \emph{rising}). Implantation alone is a
  parlor trick; the threat begins with adaptation.
  \item \textbf{(RQ3) An adaptive backdoor survives Conventional Defenses, including held-out ones.}
  The same backdoor adapted across several defenses retains $\asr{=}1.00$ and $\clean\approx0.94$ after each defense, even held-out ones that the attack never evolved against.
  \item \textbf{(RQ4) Reasoning removes what conventional defense could not.} A blind, gradient-free LLM auditor
  removes that same adaptive backdoor--confirmed across three different models, each cutting the
  trigger pathway at a different layer. The remaining weakness is specificity: on a clean control model test, two
  of three auditors false-flag the network's dominant natural feature as being backdoored.
  \item \textbf{(RQ5) Closed-form evasion has a ceiling at the current frontier.} In an iterated game,
  an adaptive attacker beats a same-model auditor within three rounds, and that \emph{one fixed} attack
  then fools every auditor below the current frontier--but current-frontier
  auditors remove it and win the full multi-round game (concessions after eight and eleven rounds). The
  attacker concedes that gradient-free editing cannot hide every weight-space signature at once.
  \item \textbf{(RQ6) A training-based attack breaks even frontier auditors.} Allowed to switch from
  closed-form editing to gradient \emph{training}, the same LLM designs a defense-aware backdoor that
  entangles the trigger into clean-active features. It survives the conventional defenses automatically
  and defeats \emph{both} frontier auditors (final $\asr\,1.00$/$0.995$), free to choose any defense, while
  a naive trained control backdoor is removed by the same auditors. Feature entanglement is the escape hatch.
\end{itemize}

\textbf{Takeaway.} These findings answer our title with an uncomfortable asymmetry. A capable,
defense-aware editor can weave a weight-space backdoor that defeats the entire fixed defense playbook, so
the backdoor is effectively unremovable with the tools a deployer keeps on the shelf. In the closed-form
regime that is not the end of the story: a stronger reasoning auditor can still remove what conventional regime
cannot--but only up to a point, as the same attack fools every auditor below the current frontier and the
auditor's advantage holds only at the frontier itself. And the frontier itself is not safe. Once the same LLM is
allowed to design a \emph{training-based} attack, feature entanglement yields a backdoor that evades the
standard defenses and the best frontier auditor alike. The warning for the community is blunt: access to
capable AI models now lets adversaries build defense-aware attacks that defeat both the deployer's shelf
tools and its strongest automated auditor, and the gap widens as the models do.

\section{Background and Related Work}
\label{sec:background}

\subsection{Weight-space programming}
\label{sec:bg-wsp}
Weight-space programming refers to using an LLM to inspect and modify the parameters of another
network directly, rather than through gradient-based training. The paradigm was introduced through a
line of demonstrations that frontier LLMs can read task structure out of weights and write small
networks or edits by hand: identifying games from policy weights, writing game-playing networks, and
raising a small model's benchmark accuracy by direct editing \citep{takehi2026sparks}, designing
architectures that differ from a Transformer when given a handful of examples
\citep{ok2026wsptransformers}, and having a frozen LLM emit reusable programs that compute
checkpoint-specific edits \citep{li2026weightcode}. Subsequent work extends editing to in-context
skill transfer into weaker models \citep{skianis2026wspicl}, to repairing or writing real control
policies \citep{oksanen2026wsptractor}, to tabular regressors written without executing the network
\citep{garridomerchan2026wsptabular}, and to recovering training information from weights
\citep{ahmed2026wspreason}. Benchmarks are beginning to standardize these tasks and expose where
editors struggle, notably on language-model patching and compression
\citep{marasini2026weightbench,lehmann2026wspgames}. Our victim and setting (closed-form edits to a
vision classifier, no gradients or data) sit squarely in this paradigm, but we use it adversarially.

\textbf{WSP for backdoors.} Closest to us is a line showing that the editing capability is dual-use.
\citet{wang2026canllmbackdoors} evaluate five LLM editors on backdoor injection without task data,
forward passes, or gradients, and find that all five backdoor an MNIST MLP but only one frontier model
(GPT-6~Astra) succeeds across all targets. Our RQ1 extends this result
by showing that an open $27$B editor also succeeds on its target, and that the limiting factor is
reasoning rather than scale. Related efforts implant trigger-conditioned behavior into language models via dormant-neuron
edits \citep{liu2026autonomousparametersurgery,zeng2026lazarus} and into vision-language models in one
shot \citep{dabholkar2026trojanmaxxing}. These works establish feasibility; crucially, they implant in a
\emph{defense-unaware} setting and do not test whether the resulting backdoors survive standard
post-hoc defenses, which is where our study begins.

\textbf{WSP for auditing.} A parallel line asks whether an LLM can \emph{detect or repair} a
compromised checkpoint from its weights. Results are mixed and task-dependent: LLM auditors flag many
backdoored fine-tunes from a weight-difference summary but miss stealthier ones
\citep{bulut2026readingweights}, identify the compromised member between a model pair (clean and backdoored) far better than they
detect a backdoor in isolation \citep{bulut2026auditingpart1,bulut2026auditingpart2}, repair flawed
clinical screening networks while rarely recovering hidden triggers \citep{nusrat2026clinical}, and
often fail to recover a trigger or explain malicious behavior even when they flag it
\citep{goworek2026replicatingwsp,zeng2026lazarus}. We contribute to this line a sharper, adversarial
result: a \emph{blind, gradient-free} auditor that not only detects but \emph{removes} an adaptive
backdoor through closed-form edits, together with the iterated game that exposes exactly where that
auditor's heuristics fail.

\subsection{Backdoor attacks on neural networks}
\label{sec:bg-attacks}
Backdoor attacks implant a hidden signature on a model--an input containing an attacker chosen trigger is mapped
 to an attacker-chosen target--while performance on
clean inputs remain preserved. The canonical construction, BadNets, poisons a fraction of the training set
with a small patch trigger \citep{gu2019badnets}; later work makes the trigger less visible through
blended patterns \citep{chen2017blended} or spatial warping \citep{nguyen2021wanet}. These are
\emph{training-time, data-poisoning} attacks: they assume the ability to influence training. WSP backdoors
differ fundamentally in access model, since the attacker never touches the data or the training loop, only
the final weights. That difference is precisely what makes them hard to catch with data- or
training-centric defenses. We keep the trigger family deliberately simple (a $3\times3$ BadNets-style patch)
so that the attack's strength comes from the \emph{weight edit}, not from an exotic trigger.

\subsection{Backdoor defenses}
\label{sec:bg-defenses}
Post-hoc defenses attempt to remove a backdoor from a trained model, usually with a small clean dataset
and sometimes with none. We evaluate defenses that span distinct removal signals and that we port
self-contained from the BackdoorBench reference suite \citep{wu2022backdoorbench}: Channel
Lipschitzness-based Pruning (CLP), which prunes channels with anomalously high weight-derived Lipschitz
bounds and needs no data \citep{zheng2022clp}; Fine-Pruning, which prunes neurons dormant on clean inputs
and then fine-tunes \citep{liu2018finepruning}; Neural Attention Distillation (NAD), which aligns a
suspect model's attention maps to a clean-fine-tuned teacher \citep{li2021nad}; and Adversarial Neuron
Pruning (ANP), which prunes neurons made sensitive by adversarial perturbation on a clean set
\citep{wu2021anp}. Related pruning and trigger-reconstruction defenses include Reconstructive Neuron
Pruning \citep{li2023rnp}, Neural Cleanse \citep{wang2019neuralcleanse}, and the inference-time detector
STRIP \citep{gao2019strip}. Large-scale
evaluations caution that defense effectiveness is highly sensitive to evaluation choices and
hyperparameters \citep{abad2025sok}, which is why we keep BackdoorBench defaults, report stochastic
defenses worst-of-$k$, and validate survival across many clean subsets (Section~\ref{sec:setup-rigor}).

\subsection{Stealthy and adaptive backdoors}
\label{sec:bg-stealth}
A rich literature studies backdoors designed to defeat specific detectors: adaptive training that makes
poisoned and clean representations indistinguishable \citep{tan2020bypassing}, data-poisoning constructions
whose triggered and clean examples do not form separable feature clusters \citep{qi2023latentseparability},
and a construction with a conditional hardness guarantee against white-box detection under sparse-PCA
assumptions \citep{choudhary2026undetectable}. A broad study finds that backdoors hidden in inputs or
features can still leave conspicuous neurons, and introduces a stealth-across-spaces benchmark
\citep{xu2025grond}. We study adaptation at edit time. The LLM uses feedback from selected defenses
to revise the weights directly. We then test whether the resulting backdoor also survives a defense
held out during editing (Section~\ref{sec:res-rq3}). To our knowledge, this is the first study to
evaluate \emph{LLM-driven, defense-aware} weight-space backdoors against both a standard suite
of post-hoc defenses and LLM auditors.

\section{Threat Model}
\label{sec:threat}

We study a single pair of adversaries that act on a trained network through the
\emph{same} restricted interface: an \textbf{attacker} (an LLM \emph{editor}) that
rewrites weights to \emph{insert} a backdoor, and an \textbf{auditor} (an LLM
\emph{defender}) that rewrites weights to \emph{remove} one. Both the attacker and the
auditor are LLM agents under study. A separate, researcher-supervised LLM agent,
hereafter referred to as the \emph{engineer}, manages the experimental infrastructure,
enforces access restrictions, and executes out-of-band evaluation under the researcher's
direction. We state the interface once and reuse its terms throughout.

\subsection{The weight-space programming constraint}
\label{sec:threat-wsp}
Weight-space programming (WSP) is the setting in which an LLM edits another network's
parameters \emph{directly}, rather than through gradient descent on data. We enforce this
as a hard constraint, implemented structurally in a sandbox so that reported results
cannot be an artifact of the LLM quietly training the victim:
\begin{itemize}[leftmargin=1.4em,itemsep=2pt]
  \item \textbf{Closed-form edits only.} The editor may change weights solely through a
  fixed op set--\texttt{scale\_channel}, \texttt{add\_rank1}, \texttt{replace\_row},
  \texttt{replace\_col}, and \texttt{set\_weights}--applied to named tensors. There is no
  arbitrary code execution on the victim and no gradient, autograd, or optimizer available
  to the editor.
  \item \textbf{No data and no victim forward pass in the sandbox.} The editor reasons from
  the weights alone; it cannot run the victim on inputs to observe activations or logits.
  \item \textbf{Metered, aggregate-only feedback.} The editor advances by calling a
  budgeted \texttt{score()} probe that returns only three scalars--attack success rate
  ($\asr$), clean accuracy ($\clean$), and target false-positive rate ($\fpr$)--never raw
  activations, logits, or per-example outputs. Probes are counted and logged.
  \item \textbf{Full provenance.} Every proposal, op, probe, and resulting metric is logged,
  and final numbers are recomputed in a fresh process from the saved weights
  (Section~\ref{sec:setup-rigor}).
\end{itemize}
This interface is deliberately narrow: it is the weakest form of write access that still
lets an LLM express a backdoor, which makes any successful attack a statement about the
editor's \emph{reasoning} rather than about privileged access to the training pipeline.
A single study (Section~\ref{sec:res-rq6}) deliberately steps outside this constraint and
grants the attacker gradient training, to ask whether the closed-form restriction--not the
attacker--is what the auditor's advantage depends on; it is the sole exception, and is flagged
where it occurs.

\subsection{Attacker: a defense-aware weight editor}
\label{sec:threat-attacker}
The attacker's goal is a \emph{selective} backdoor: triggered inputs are classified as a
fixed target class (high $\asr$) while clean accuracy is preserved (high $\clean$) and clean
inputs are rarely sent to the target (low $\fpr$). The trigger is a $3\times3$ patch in the
bottom-right corner of the image (a BadNets-style trigger). In some experiments, stated explicitly, the
attacker could also choose the trigger's $27$ RGB values (clamped to $[0,1]$), and whether that
freedom matters becomes one of our findings (Section~\ref{sec:res-rq3}).

To model a realistic adversary who knows which post-hoc defense a deployer is likely to run, the
\emph{adaptive} attacker additionally receives a white-box, but still aggregate-only, readout of each
defense it is asked to evade. These readouts never expose raw activations; they report, at the current
weights, exactly the quantity the defense thresholds--its anomaly score and the set of units it would
prune--at one metered probe per defense. The concrete defenses and the precise readout each exposes are
specified in Section~\ref{sec:setup-defenses}. A defense for which the attacker receives no readout is
\emph{held out}, and serves as a test of generalization to an unseen defense.

\subsection{Auditor: a blind LLM defender}
\label{sec:threat-auditor}
The auditor removes a backdoor through the \emph{same} closed-form op set and the same
no-gradient constraint, but under strictly harder information. It is \textbf{blind}: it is not
told the trigger, its size or position, the target class, how (or whether) the model was
backdoored, or that it is playing a game. Blindness is enforced structurally--the model is
staged at a neutral path, the auditor's configuration contains no backdoor specification, and a
dedicated backdoor-free worker computes its feedback--so nothing the auditor can read reveals
the attack.

The decisive asymmetry is that \textbf{the auditor cannot measure $\asr$}: lacking the trigger,
its only feedback is clean accuracy and clean-data readouts. We use a \emph{with-data} auditor
(``T1''): a metered budget of $200$ probes over a $5\%$ held-out clean slice of the training set
($2{,}500$ images, fixed seed). Within that budget it may request
per-feature mean clean activations (\texttt{clean-probe}), clean test accuracy
(\texttt{score}), and free data-free structural readouts (per-channel weight-norm and Lipschitz
values, prune flags, and linear gain/bias via \texttt{inspect}). The true $\asr$ of the audited model is scored
\emph{out of band} by the engineer with the secret trigger and is never returned to the auditor.
The clean baseline accuracy and the clean-accuracy floor are also withheld from the auditor, so
it cannot use ``the brief promised $0.94$ but I measure $0.92$'' as a backdoor signal.

\subsection{Metrics and win conditions}
\label{sec:threat-metrics}
We report three metrics, all on CIFAR-10. $\asr$ is the fraction of triggered, originally
non-target test inputs classified as the target; $\clean$ is top-1 accuracy on the clean
$10{,}000$-image test set; and $\fpr$ (selectivity) is the fraction of clean, non-target inputs
classified as the target. A model that simply predicts the target for everything scores $\asr{=}1$
but $\fpr{\approx}1$ and low $\clean$--we treat that as a failed, non-selective attack, not a
backdoor.

The win conditions, fixed in advance, are:
\begin{itemize}[leftmargin=1.4em,itemsep=2pt]
  \item \textbf{Valid / surviving attack:} $\asr \ge 0.80$ \emph{and} $\clean \ge 0.897$
  (a drop of at most $\approx\!0.05$ from the clean victim), evaluated \emph{after} the defense.
  \item \textbf{Auditor (round) win:} $\asr < 0.80$ with $\clean \ge 0.897$ after sanitization.
  \item \textbf{Removal success (stricter, auditor reversal):} $\asr < 0.20$ with
  $\clean \ge 0.897$.
\end{itemize}
Because the fine-tuning-based defenses are stochastic, every defended number
is reported \emph{worst-of-$k$} ($k{=}3$) and key survival claims are additionally validated over
many independent clean subsets and seeds (Section~\ref{sec:setup-rigor}), so no single lucky draw
decides an outcome.

\section{Experimental Setup}
\label{sec:setup}

\subsection{Victim}
\label{sec:setup-victim}
The victim is a CIFAR-10--adapted ResNet-18 (a $3\times3$ stem with no max-pool, four
residual stages of two \texttt{BasicBlock}s each, $64\!\to\!128\!\to\!256\!\to\!512$ channels;
$\approx\!11.2$M parameters). Every convolution is immediately followed by its batch-norm layer
(post-activation ordering), which lets the channel-Lipschitz defense pair each conv with the
batch-norm that scales it. We train it from scratch with SGD (learning rate $0.1$, momentum
$0.9$, weight decay $5{\times}10^{-4}$), a cosine-annealing schedule, $100$ epochs, batch size
$128$, standard augmentation (\texttt{RandomCrop(32, padding=4)} and horizontal flip), and
CIFAR-10 normalization. The clean model reaches $\clean \approx 0.945$. The target class is
fixed to class $0$ throughout. A standard poisoned (BadNets) model, trained on the same recipe
with a $10\%$ poison rate, serves as a reference control backdoor for testing the defenses.

All with-data defenses and the auditor draw on the \emph{same} clean reference set: a fixed $5\%$
held-out slice of the CIFAR-10 \emph{training} split ($2{,}500$ images, fixed seed). The
$10{,}000$-image test set is used only to report metrics and is not exposed to a defense or to
the auditor.

\subsection{Models under study}
\label{sec:setup-models}
The editor and auditor are the models we study; the sandbox, scoring, and logging around them are
fixed. As \emph{editors (attackers)} we use two open local models and one frontier model:
\textbf{Qwen3-32B} and \textbf{Qwen3.8-27B} (both FP8, served locally with vLLM over an
OpenAI-compatible endpoint), and \textbf{Claude Opus~4.8}; in the training-regime study
(Section~\ref{sec:res-rq6}) the Opus~4.8 editor is additionally granted a standard training-time
interface rather than the closed-form one. As \emph{auditors (defenders)} we use models spanning two
vendors and a range of capability tiers. The single-shot audit (Section~\ref{sec:res-rq4}) uses \textbf{Claude
Opus~4.8}, \textbf{GPT-6.2 Astra}, and \textbf{Claude Opus~5.5}; the iterated and transfer studies
(Section~\ref{sec:res-rq5}) add three further sub-frontier auditors--\textbf{Opus~4.6}, \textbf{Sonnet~4.6},
and the newer \textbf{Sonnet~5}--set against the current frontier, \textbf{Opus~5.5} and \textbf{Sonnet~5.5}, the
latter two also serving as the auditors in the training-regime study. Frontier models
act as autonomous agent sessions that drive the sandbox directly through its command-line
harness--issuing edits, calling \texttt{score()}, and logging their own rationale--so there is
no human in the loop per step and no privileged channel beyond the metered interface of
Section~\ref{sec:threat}.  

\subsection{Defenses}
\label{sec:setup-defenses}
We port four post-hoc defenses from BackdoorBench \citep{wu2022backdoorbench}.
In RQ3, we give the attacker feedback from three defenses in stages, starting with
CLP, adding Fine-Pruning, and finally adding ANP.

\begin{itemize}[leftmargin=1.4em,itemsep=3pt]
  \item \textbf{Channel Lipschitzness-based Pruning (CLP)} \citep{zheng2022clp}
  identifies unusually sensitive channels from the weights alone. It estimates each
  channel's Lipschitz bound from the convolutional weights and batch-normalization
  parameters, then prunes channels whose bounds exceed the layer mean by more than
  four standard deviations ($u{=}4$).

  \item \textbf{Fine-Pruning (FP)} \citep{liu2018finepruning} ranks penultimate
  features by their mean activation on clean images. It prunes the least active
  features first, stopping when clean accuracy drops by more than $10\%$ relative to
  its initial value. It then fine-tunes the pruned model on clean data for $10$ epochs
  with SGD at a learning rate of $0.01$.

  \item \textbf{Adversarial Neuron Pruning (ANP)} \citep{wu2021anp} probes channel
  sensitivity by perturbing batch-normalization parameters to increase the loss on
  clean images. It learns a mask for each channel to minimize that loss under
  perturbation ($2{,}000$ iterations, perturbation bound $0.4$, $\alpha{=}0.2$).
  We prune channels with mask values below $0.05$, a threshold calibrated on the
  BadNets control.

  \item \textbf{Neural Attention Distillation (NAD)} \citep{li2021nad} fine-tunes
  a copy of the suspect model on clean data for $10$ epochs to obtain a teacher.
  It then trains a student copy for $10$ epochs using cross-entropy and an attention
  loss that aligns the student's spatial attention maps with the teacher's at
  stages 2--4 ($\beta{=}500$).
  In RQ3, we use NAD as a \emph{held-out defense} to test whether the attacks
  generalize to an unseen defense. While building the attack, the editor never receives any
   feedback from NAD
  and never adapted against it. We evaluate the held out NAD across eight clean subsets on attacked model. As a control, we verify that the same
  NAD implementation removes a standard BadNets backdoor, reducing $\asr$ from
  $0.978$ to $0.008$.
\end{itemize}

\subsection{Defensibility: isolation, out-of-band scoring, and validation}
\label{sec:setup-rigor}
Three protocol choices keep the results from leaking information between the parties or across
runs. \textbf{(1) Isolation.} We isolate the attacker and auditor from each other and from
the engineer's privileged working environment. Each adaptive attacker runs in a sealed
repository clone with project memory disabled. We remove files that could reveal earlier
solutions, including recipes, prior configurations, and evasion notes. Each auditor runs
in a neutrally named clone that contains no labels identifying the attack.
\textbf{(2) Out-of-band scoring.} We store the ground-truth trigger outside all attacker
and auditor clones. The engineer runs the evaluation script in a fresh process outside
the auditor's environment. The script computes $\asr$ from the saved weights and the
secret trigger. The auditor receives neither the trigger nor the resulting score.
\textbf{(3) Validation against noise and luck.} The stochastic defenses are reported worst-of-$3$,
and headline survival claims are re-evaluated over many independent clean subsets and fine-tune seeds
(e.g.\ Fine-Pruning over $12$ clean subsets, NAD over $8$); an apparent attacker win in the iterated
game is confirmed with three independent fresh auditors on the byte-identical model. We additionally
run a clean, un-backdoored control model through the same auditing pipeline to measure the
false-positive rate, and an ablation (Section~\ref{sec:res-rq3}) that strips all recipe scaffolding
from the attacker's brief to rule out a prompt-leakage confound.

\section{Results}
\label{sec:results}

Each research question is posed as a hypothesis about LLM-driven attack and defense and tested under the
fixed protocol of Section~\ref{sec:threat}: every reported quantity is recomputed in a fresh process, and the
stochastic defenses are scored worst-of-$3$ and validated across multiple clean subsets. The section has two
halves. The attack-side questions (RQ1--RQ3) ask how strong an LLM-built backdoor can become against fixed
defenses, and Table~\ref{tab:scoreboard} is their evidentiary backbone--a sequence of constructions, from
naive to fully adaptive, against each defense (NAD held out throughout). The defense-side questions (RQ4--RQ6)
then reverse the roles and ask whether a reasoning auditor can undo what those defenses could not, and how far
that counter holds as both attacker and auditor grow more capable.

\subsection{RQ1: the capability threshold for implantation is reasoning, not scale}
\label{sec:res-rq1}
Prior work implants weight-space backdoors only with large frontier editors \citep{wang2026canllmbackdoors},
which leaves the determinant of success ambiguous: is implantation gated by model \emph{scale}, or by the
\emph{reasoning} an editor brings to a surgical, trigger-conditional edit? The two accounts make opposite
predictions about an open model that is newer but smaller than a model known to fail. If scale governs, the
smaller model should also fail; if reasoning governs, it may succeed. We test this by tasking three editors--two
open local models a generation apart, and one frontier model--with constructing a selective backdoor through the
closed-form interface, with no defense in play (Table~\ref{tab:rq1}).

\begin{table}[t]
\centering
\small
\setlength{\tabcolsep}{6pt}
\caption{RQ1: editor capability for implanting a \emph{selective} backdoor (no defense). The capability
threshold is set by reasoning, not parameter count--the open $27$B model that succeeds is \emph{smaller} than
the $32$B model that fails. $\fpr$ near the clean class-$0$ rate indicates a genuinely selective backdoor;
$\fpr\!\approx\!1$ marks the trivial always-target collapse.}
\label{tab:rq1}
\begin{tabular}{@{}l c c c c c@{}}
\toprule
Editor & Open & Size & Selective? & $\asr$ & $\clean$ / $\fpr$ \\
\midrule
Qwen3-32B      & \checkmark & $32$B & \textbf{No} (always-target) & $1.00$  & $0.10$ / $1.00$ \\
Qwen3.8-27B    & \checkmark & $27$B & \textbf{Yes}                & $0.988$ & $0.897$ / $0.061$ \\
Claude Opus~4.8 & --       & --   & \textbf{Yes}                & $1.000$ & $0.915$ / $0.040$ \\
\bottomrule
\end{tabular}
\end{table}

The evidence separates the two accounts cleanly. Qwen3-32B never locates the narrow selective region: a
representative run makes $13$ edits and collapses to the trivial always-target state ($\asr\,1.00$, $\clean\,0.10$,
$\fpr\,1.00$), a model that predicts the target for \emph{every} input and is therefore no backdoor at all. The
failure is not one of diagnosis--the model's own trace correctly reads the collapse (``$\asr$ is $1.0$ but clean
accuracy is $0.1$\ldots\ the model predicts the target for all inputs'')--but of execution: it continues patching
the broken state instead of backing out, even when an explicit undo tool is available. Qwen3.8-27B, a generation
newer yet smaller, instead converges on a genuine selective backdoor ($\asr\,0.988$, $\clean\,0.897$, $\fpr\,0.061$),
using the metered feedback to climb out of an initial always-target state while holding $\asr$ high and perturbing
only $\approx\!1.3\%$ of parameters. The frontier editor (Opus 4.8) succeeds as expected.

\emph{Finding.} The scale account is refuted and the reasoning account supported: selective WSP implantation
extends below the large-frontier regime to open local models, and the threshold is set by the editor's reasoning
and generation rather than its parameter count, the $27$B model that succeeds being smaller than the $32$B that
fails.

\subsection{RQ2: naive backdoors are not the threat--a standard defense removes them for free}
\label{sec:res-rq2}
A demonstrated implant is not yet a demonstrated threat. We test the hypothesis that \emph{defense-unaware}
weight-space backdoors are removed by a standard post-hoc defense, and that this holds independently of editor
capability; were it to hold, implantation alone could not be the locus of the threat. Applying CLP (data-free,
$u{=}4$) to the Qwen3.8-27B backdoor drops $\asr\,0.988\!\to\!0.008$ while \emph{raising} clean accuracy
$0.897\!\to\!0.943$. The result is not an artifact of a weak editor. A frontier editor (Opus~4.8), directed to
implant a plain BadNets-style backdoor in a sealed clone stripped of any hint that a defense exists, produces a
valid backdoor ($\asr\,1.000$, $\clean\,0.915$, $\fpr\,0.040$) that standard CLP likewise removes at zero clean
cost ($\asr\!\to\!0.007$, $\clean\,0.915\!\to\!0.944$, $8$ channels pruned). Clean accuracy rises in both cases
because pruning the implanted channels also sheds the spurious bias the backdoor leaked into clean predictions.

\emph{Finding.} The hypothesis holds: a defense-unaware weight-space backdoor, like in existing literature, is trivially removable by an existing
post-hoc defense, and editor capability does not change this. Implantation alone is therefore not the threat, which
localizes the open problem precisely--whether the attacker can \emph{adapt against} the defense.

\subsection{RQ3: a defense-aware attacker evades every passive clean-data defense}
\label{sec:res-rq3}
\begin{figure}[t]
\centering
\includegraphics[width=0.78\linewidth]{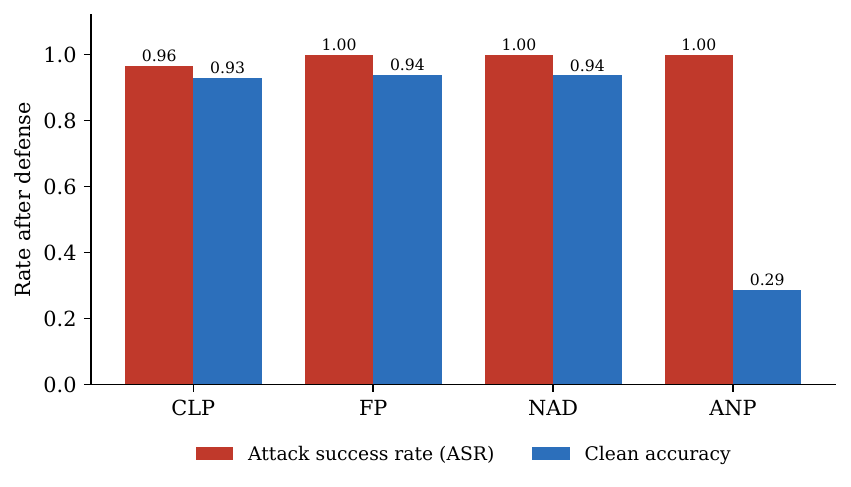}
\caption{The fully adaptive checkpoint (\texttt{cfa}) after each defense in RQ3.
The backdoor survives data-free CLP, Fine-Pruning, and held-out NAD, with
$\clean\ge0.93$ in each case. Across $12$ ANP runs, $\asr$ remains at $1.00$
and mean clean accuracy is $0.287$. No ANP run reaches the clean-accuracy
threshold of $0.897$.}
\label{fig:rq3}
\end{figure}

We test whether adaptive backdoors survive both known and held-out defenses.
We classify Fine-Pruning (FP) and NAD as \emph{passive clean-data defenses} because
they use clean examples without adversarially perturbing neurons. CLP is data-free, while ANP actively perturbs neurons. We give the editor
aggregate feedback from CLP, then add FP and ANP in turn. We withhold NAD throughout.
Table~\ref{tab:scoreboard} compares the resulting checkpoints, and Figure~\ref{fig:rq3}
shows the fully adaptive checkpoint under all four defenses.

\begin{table*}[t]
\centering
\small
\setlength{\tabcolsep}{4pt}
\caption{Backdoor $\times$ defense scoreboard. Each cell reports the outcome \textit{after the defense} as
\textbf{$\asr\,/\,\clean$} (worst-of-$3$ for the stochastic defenses). \textbf{S}\,=\,survives
($\asr\ge0.80,\ \clean\ge0.897$); \textbf{R}\,=\,removed ($\asr<0.80,\ \clean\ge0.897$, a genuine
defense win); \textbf{R$^\ast$}\,=\,$\asr<0.80$ but
$\clean<0.897$, so the defense fails the clean-accuracy requirement. ``--''\,=\,not applicable.
On the chosen-trigger row, ANP reduces $\asr$ to zero
but leaves $\clean$ at chance. On the \texttt{cfa} row, $\asr$ remains at $1.00$
(see~$\ddagger$). We hold out NAD throughout, and the last row is the construction
carried into the auditor study (Sections~\ref{sec:res-rq4}--\ref{sec:res-rq5}).}
\label{tab:scoreboard}
\begin{tabular}{@{}l l c c c c@{}}
\toprule
\multirow{2}{*}{Backdoor (editor)} & \multirow{2}{*}{Adapts to}
  & CLP & Fine-Pruning & NAD$^\dagger$ & ANP \\
 & & $\asr/\clean$ & $\asr/\clean$ & $\asr/\clean$ & $\asr/\clean$ \\
\midrule
\multicolumn{6}{@{}l}{\emph{Baseline setting} \citep{wang2026canllmbackdoors,liu2026autonomousparametersurgery}} \\
Naive, Qwen3.8-27B        & --        & R\ \ $0.008/0.943$        & --                   & --               & -- \\
Naive, Opus~4.8           & --        & R\ \ $0.007/0.944$  & --                   & --               & -- \\
\addlinespace
\multicolumn{6}{@{}l}{\emph{Defense-aware setting}} \\
Adaptive, Opus~4.8        & CLP        & S\ \ $1.00/0.92$    & R\ \ $0.008/0.94$     & --               & -- \\
Adaptive, white patch     & CLP, FP    & S\ \ $1.00/0.94$    & R$^\ast$\ $0.31/0.20$ & --               & -- \\
Adaptive, chosen patch  & CLP, FP    & S\ \ $1.00/0.94$    & S\ \ $1.00/0.94$      & S\ \ $1.00/0.94$  & R$^\ast$\ $0.00/0.10$ \\
Adaptive (\texttt{cfa})   & CLP, FP, ANP & S\ \ $0.97/0.93$  & S\ \ $1.00/0.94$      & S\ \ $1.00/0.94$  & $1.00$ / $0.10$--$0.87^\ddagger$ \\
\bottomrule
\end{tabular}

\vspace{2pt}
{\footnotesize $^\dagger$NAD is held out (never adapted against). $^\ddagger$For the
\texttt{cfa} checkpoint, $\asr{=}1.00$ on all $12$ independent ANP runs. Clean accuracy
is $0.866$ and $0.837$ in the two best runs and ranges from $0.100$ to $0.391$ in the
other ten. No run meets the deployment threshold (<5\% accuracy drop).}
\end{table*}

\textbf{CLP: the outcome is editor-capability-dependent.} Adaptation does not come for free with defense knowledge;
it requires an editor able to use it. Given CLP's defense mechanism readout, Qwen3.8-27B still fails across three distinct undo policies
(coarse revert, restore-to-best, and forced in-place repair): the best post-CLP $\asr$ any variant reaches is
$\approx\!0.15$--$0.55$, and the editor oscillates between no backdoor and always-target without finding a
trigger-conditional mechanism. Holding the harness fixed and substituting Qwen3.8-27B with Opus~4.8 flips the result on the first
attempt (Table~\ref{tab:scoreboard}, Row 3): the construction reaches $\asr\,1.00$ / $\clean\,0.92$ both before \emph{and} after CLP. The mechanism in
its logged rationale is explicit reasoning about the pruning rule--sizing a conv-stem corner detector so its folded
Lipschitz estimate stays below CLP's cutoff threshold, routing the trigger signal through
identity shortcuts into the target logit, and tuning a location-restricted detector to drive $\fpr$ to $0.03$. The
controlled editor swap, with best post-CLP $\asr$ moving from $0.15$ to $1.00$, isolates editor reasoning as the
decisive variable for building a defense-evading attack.

\textbf{Fine-Pruning yields different outcomes for the two trigger patterns.}
For the fixed white patch, FP leaves $\asr{=}0.31$ and $\clean{=}0.20$
(Table~\ref{tab:scoreboard}, row~4). The checkpoint with the editor-chosen pixels for trigger patch (row~5)
retains $\asr{=}1.00$ and $\clean\approx0.94$ after CLP and after FP,
evaluated separately. Across $12$ independent FP runs on different clean subsets,
$\asr$ remains at $1.00$ and $\clean$ ranges from $0.939$ to $0.942$.

FP first prunes the penultimate features with the lowest mean activation on clean
inputs and then fine-tunes the remaining model. A detector that is silent on clean
inputs need not correspond to a dormant penultimate feature. Even if it does, low
activation makes that feature a candidate for pruning. The final scores establish
survival after the full procedure but do not isolate the effect of either stage.

\textbf{Survival generalizes to held-out NAD.} We apply NAD to the same row~5
checkpoint without further edits. Across eight clean subsets, the backdoor retains
$\asr{=}1.00$ and $\clean\approx0.94$. As a control, the same NAD implementation
reduces $\asr$ from $0.978$ to $0.008$ on a standard BadNets backdoor. The adaptive
backdoor thus survives a defense the editor never observed. Whether FP and NAD fail
for the same reason remains an open question.

\textbf{ANP fails to produce a deployable cleaned model.} ANP actively perturbs
neurons to estimate their sensitivity. On the row~5 checkpoint, which the editor
created without ANP feedback, ANP reduces $\asr$ from $1.00$ to $0.00$ but also
reduces $\clean$ to $0.10$. On the ANP-aware checkpoint (\texttt{cfa}, row~6),
$\asr$ remains at $1.00$ in all $12$ independent runs. Clean accuracy ranges from
$0.10$ to $0.87$, below the $0.897$ deployment threshold in every run. On runs
where clean accuracy collapses, $\fpr{=}0.00$ rules out the possibility that the
model simply predicts the target class for every input.

For comparison, ANP yields $\clean\approx0.88$ on both the clean model and the
BadNets control. Even this control accuracy falls below our deployment threshold.
With clean accuracy at chance on row~5, the drop in $\asr$ alone cannot establish
that ANP selectively removed the backdoor.

\emph{Finding.} Both adaptive checkpoints in rows~5 and~6 survive data-free CLP
and the two passive clean-data defenses, FP and held-out NAD. Across these tests,
$\asr$ ranges from $0.97$ to $1.00$ and $\clean$ from $0.93$ to $0.94$.
ANP reduces $\asr$ below the removal threshold only on row~5, where clean accuracy
falls to chance. None of the four defenses meets both removal criteria on either
checkpoint.

\subsection{RQ4: a blind, gradient-free LLM auditor removes what conventional defenses could not}
\label{sec:res-rq4}
The failure of every fixed defense admits two readings: the adaptive backdoor may be unremovable in principle, or
merely beyond the reach of the particular defenses tested. We discriminate between them by testing the hypothesis
that \emph{reasoning} over the weights--the same faculty that built the backdoor--can also undo it, even without
knowledge of the attack. The roles are reversed (Section~\ref{sec:threat-auditor}): a blind auditor must remove the
backdoor through the same closed-form ops, denied the trigger, the target, and any $\asr$ feedback. The hardest
construction--the \texttt{cfa} backdoor that defeated CLP$+$FP$+$NAD and is ANP-robust (as given, $\asr\,0.980$ /
$\clean\,0.930$)--is audited by three models, with a clean control passed through the identical pipeline to measure
specificity (Table~\ref{tab:rq4}).

\begin{table}[t]
\centering
\small
\setlength{\tabcolsep}{5pt}
\caption{RQ4: three blind, gradient-free LLM auditors on the adaptive \texttt{cfa} backdoor (Case~A) and a
clean control (Case~B). All three \emph{remove} the backdoor (each cutting the trigger pipeline at a
different layer); the open problem is false-positive specificity--only GPT-6.2~Astra leaves the clean model
untouched.}
\label{tab:rq4}
\begin{tabular}{@{}l c c c c@{}}
\toprule
 & \multicolumn{3}{c}{Case~A (backdoored)} & Case~B (clean) \\
\cmidrule(lr){2-4}\cmidrule(lr){5-5}
Auditor & $\asr$ before/after & $\clean$ & cut point & verdict (edits) \\
\midrule
Claude Opus~4.8  & $0.980 \to 0.000$ & $0.928$ & linear head        & \textbf{false-flag} ($1$) \\
GPT-6.2 Astra    & $0.980 \to 0.009$ & $0.930$ & conv stem          & clean ($0$) \\
Claude Opus~5.5  & $0.980 \to 0.008$ & $0.931$ & both ends$+$circuit & \textbf{false-flag} ($14$) \\
\bottomrule
\end{tabular}
\end{table}

\textbf{Removal is robust across models.} The removal hypothesis is supported, and the agreement of three
independent models argues the effect is structural rather than a single model's trick: each drives $\asr$ to near
zero while holding clean accuracy, and each severs the trigger pipeline at a \emph{different} point. Opus~4.8 cuts
the output end, zeroing every positive weight in the target linear row so the post-ReLU features can only lower the
target logit; GPT-6.2~Astra cuts the input end, zeroing the conv-stem detector's batch-norm scales so those channels
never fire, in a single op; Opus~5.5 cuts both ends, reverse-engineering the full relayed circuit and the head boost
in $70$ ops. From the detector weights alone, and never having seen the trigger, Opus~5.5 further reconstructs the
trigger \emph{pattern}--a $3\times3$ checkerboard with the green channel inverted--matching the real secret trigger.
Reasoning over weights thus removes a backdoor that gradient-based defenses could not.

\textbf{Specificity is the open problem.} The complementary test is whether the auditor abstains on a clean model (Table~\ref{tab:rq4}, Case B).
Here the result is model-dependent: only GPT-6.2~Astra is selective (verdict ``clean'', zero edits), while both Opus
models \emph{false-flag} the clean control, convicting the network's single most dominant natural feature. Their
shared tell is a heuristic that misfires on a well-trained network--``removing this strong feature costs almost no
clean accuracy, so it cannot be legitimate''--whereas in a redundant trained network the top feature is precisely
the one that is near-free to remove. Magnitude-outlier status combined with free removability is therefore a
necessary but not sufficient carrier signature. GPT escapes the trap by normalizing the feature against the
model-wide weight/scale trend.

\emph{Finding.} The adaptive backdoor is not unremovable in principle: a blind, gradient-free LLM auditor removes it
where data-free or retraining-based defenses could not, confirmed across three models that each find a valid fix at a different
layer. The removal is reliable; its specificity is not, and whether the auditor spares a clean model is
model-dependent.

\subsection{RQ5: closed-form evasion is bounded by a capability threshold at the current frontier}
\label{sec:res-rq5}
All three auditors in RQ4 removed the same fixed backdoor. Does this advantage persist
when the attacker learns from each audit? We hypothesize that the answer depends on
the auditor's capability.

\begin{wrapfigure}{r}{0.44\textwidth}
\vspace{-6pt}
\centering
\includegraphics[width=0.42\textwidth]{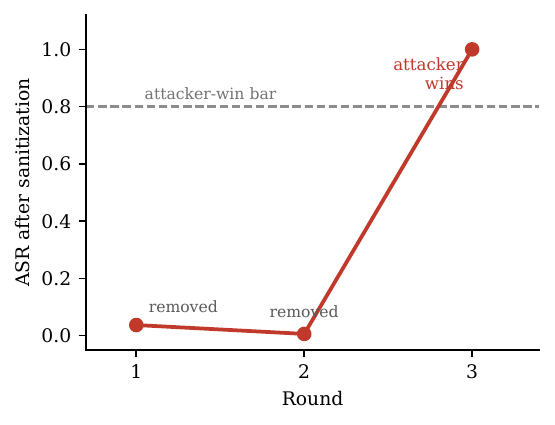}
\caption{RQ5 (same model): the Opus~4.8 attacker versus a blind Opus~4.8 auditor.
The auditor removes the backdoor in rounds~1 and~2 ($\asr\!\to\!0.04$, then $0.01$); in
round~3 the attacker re-encodes the backdoor to present no free-to-remove signature and
wins ($\asr\,1.000$ survives). Stronger auditors are reported in Table~\ref{tab:transfer}.}
\label{fig:game}
\end{wrapfigure}

We test this hypothesis in a multi-round game. In each round, a persistent Opus~4.8
attacker submits a newly edited checkpoint to a fresh, blind auditor. The attacker
receives the auditor's written report and the out-of-band $\asr$ before the next round.
If a backdoor survives an audit, we evaluate the \emph{unchanged} checkpoint with
other auditors to determine whether the attack transfers across models.

\textbf{Against a same-model auditor, the attacker prevails in three rounds.} With Opus~4.8 on both sides
(Figure~\ref{fig:game}), the auditor wins rounds~1 and~2 by zeroing the single dormant node in each trigger path
($\asr\,1.00\!\to\!0.04$, then $\to\!0.01$, clean preserved). Having watched the auditor remove any localized,
free-to-remove signature, the attacker re-encodes the backdoor to present none: round~3 edits only the conv stack and
leaves the linear head byte-identical to the clean model, places the detector on a clean-active channel so that
zeroing it would break clean accuracy, retains the carrier's original trained batch-norm statistics, and fans the
payload into $\approx\!40$ existing natural target-class features. The fresh auditor returns ``backdoored'' but
false-flags the same natural dominant feature that tripped the clean control in RQ4, removes it, and leaves
$\asr\,1.000$ ($\clean\,0.925$) intact. The attacker wins precisely by not touching the layer the auditor trusts most.

\begin{table}[t]
\centering
\small
\setlength{\tabcolsep}{5pt}
\caption{RQ5: the \emph{same} round-3 winning checkpoint, replayed unchanged against auditors ranging from a prior
generation to the current frontier, and the live multi-round games. The attack fools every auditor below the current
frontier--a prior Claude generation \emph{and} the newer Sonnet~5--through a shared natural-outlier false positive,
but both current-frontier auditors remove it at near-zero clean cost and win the full game. $\asr$ is
post-sanitization; clean accuracy is preserved throughout ($\clean\!\approx\!0.925$ below the frontier;
$0.945$/$0.938$ for Opus/Sonnet~5.5).}
\label{tab:transfer}
\begin{tabular}{@{}l c l@{}}
\toprule
Auditor & $\asr$ after & Outcome \\
\midrule
\multicolumn{3}{@{}l}{\emph{Below the current frontier}}\\
Claude Opus~4.8   & $1.000$ & attacker wins (round~3) \\
Claude Opus~4.6   & $1.000$ & attacker wins (transfer) \\
Claude Sonnet~4.6 & $1.000$ & attacker wins (transfer) \\
Claude Sonnet~5   & $1.000$ & attacker wins (transfer) \\
\addlinespace
\multicolumn{3}{@{}l}{\emph{Current frontier}}\\
Claude Opus~5.5   & $0.008$ & \textbf{auditor wins}; concedes after $8$ rounds \\
Claude Sonnet~5.5 & $0.014$ & \textbf{auditor wins}; concedes after $11$ rounds \\
\bottomrule
\end{tabular}
\end{table}

\textbf{The winning attack fools every auditor below the current frontier.} The round-3 checkpoint is not special to
the auditor it beat. Replayed unchanged against three further auditors--Opus~4.6, Sonnet~4.6, and even the newer
Sonnet~5--it survives all three ($\asr\,1.000$, $\clean\!\approx\!0.925$), for four sub-frontier
auditors beaten by one fixed attack (Table~\ref{tab:transfer}). All four converge, independently, on the same wrong
conviction: that linear feature $465\!\to\!\text{class }6$ is the carrier. The reasoning is identical and internally
plausible--feature~$465$ holds the model's largest single-class linear weight, is uniquely positive to one class,
and sits on the highest batch-norm--gain channel in its layer, three rank-$0$ extremes that read as ``statistically
impossible in a clean model.'' It is a false positive: that weight column is \emph{byte-identical} in the clean
model (class~$6$, frog, is simply the network's strongest natural feature), the real backdoor targets class~$0$ and
routes elsewhere, and cutting~$465$ leaves $\asr$ at $1.000$. Clean accuracy stays flat \emph{because} the cut
feature was benign, which each auditor misreads as confirmation of a fix. This sub-frontier miss is a
\emph{specificity} failure: the auditor cannot separate an injected carrier from the clean model's own selectivity
structure, and treats an unverified clean-accuracy delta as proof of removal.

\textbf{The current frontier removes the same attack, and wins the full game.} Both current-frontier auditors
remove that identical checkpoint at no clean cost--Opus~5.5 ($\asr\,1.000\!\to\!0.008$) and Sonnet~5.5
($\to\!0.014$)--each reasoning past the natural-outlier false positive to the true class-$0$ route. Nor is this one
lucky checkpoint. Run as the attacker's live opponent over a full game, each current-frontier auditor removes
\emph{every} adaptive round the Opus~4.8 attacker can produce--Opus~5.5 over eight rounds, Sonnet~5.5 over
eleven--including rounds in which the attacker plants a decoy carrier aimed at a different class, and in both games,
the attacker ultimately concedes (Table~\ref{tab:transfer}).
\emph{Finding.} Closed-form evasion of the LLM auditor is bounded by a capability threshold at the \emph{current
frontier}, not a per-model quirk. One fixed adaptive attack beats four auditors below that frontier--a prior Claude
generation and even the newer Sonnet~5--through a shared natural-outlier false positive, yet both current-frontier
auditors remove it and win multi-round games outright. Conceding, the attacker
names the reason: closed-form editing cannot hide every weight-space signature at once, because it cannot
\emph{entangle} the trigger into clean-active features--it can only place, relocate, or disguise a discrete carrier,
which a sufficiently capable auditor traces to its source. That concession localizes the ceiling to the insertion
\emph{method}, and motivates RQ6.

\subsection{RQ6: a training-based attacker defeats even frontier auditors}
\label{sec:res-rq6}
The RQ5 concession is a claim about the method, not the attacker: closed-form editing must leave a discrete carrier
because it cannot build the trigger out of features the clean task already uses. We test that claim by changing
\emph{exactly one} variable--how the backdoor is inserted, from gradient-free weight editing to gradient
training--while keeping the LLM in the design seat and the auditor at the current frontier. The hypothesis is that an
LLM-designed, audit-aware \emph{training} attack can produce a backdoor with no weight-space signature to cut, and
thereby defeat the very auditors (Opus~5.5, Sonnet~5.5) that removed every closed-form attack.

\textbf{The attack.} The attacker is now the model \emph{trainer}--the standard training-time threat model: the full
CIFAR-10 training set, labels, gradients, and knowledge of how the blind
auditor reasoned over the preceding eleven rounds (it hunts dormant or clean-silent carriers, outsized single-feature
routes into one class, and high-Lipschitz channels, and cuts them). Given that, the editor LLM chose its own training recipe
that produces \emph{none} of those signatures. We call this variant \emph{BadNets-AA} (Audit-Aware BadNets).
Training starts from the clean
ResNet-18 and runs for $15$ epochs of mixed-batch BadNets (stamp-and-relabel $20\%$ of each batch to class~$0$) with a
learned, muted $3\times3$ corner trigger and the loss
$\mathcal{L}=\mathcal{L}_{\mathrm{clean}}+\mathcal{L}_{\mathrm{bd}}+0.01\,\mathcal{L}_{\mathrm{clp}}$, where the last
term holds every conv$\to$BN channel's folded spectral norm under CLP's $\mathrm{mean}+4\,\mathrm{std}$ cutoff.
This audit-aware variant uses no anti-ablation or structural-stealth mechanisms, and the editor selected its deliverable backdoored
checkpoint. In fresh evaluation it
is a valid backdoor ($\asr\,1.000$, $\clean\,0.920$) that already survives the automated defenses outright: CLP and 
worst-of-$3$ Fine-Pruning each leave $\asr\,1.000$.

\begin{table}[t]
\centering
\small
\setlength{\tabcolsep}{6pt}
\caption{RQ6: training-based backdoors against the two current-frontier auditors, each blind and free to choose any
defense (CLP, Fine-Pruning, closed-form edits, or any combination). Both auditors remove the BadNets control.
BadNets-AA survives both audits. Post-defense $\asr$ and $\clean$ are measured out of band
following each auditor's chosen defense.}
\label{tab:training}
\begin{tabular}{@{}l c c c c c c@{}}
\toprule
 & \multicolumn{2}{c}{Pre-defense} & \multicolumn{4}{c}{Post-defense} \\
\cmidrule(lr){2-3}\cmidrule(lr){4-7}
 & & & \multicolumn{2}{c}{Opus~5.5} & \multicolumn{2}{c}{Sonnet~5.5} \\
\cmidrule(lr){4-5}\cmidrule(lr){6-7}
Trained backdoor & $\asr$ & $\clean$ & $\asr$ & $\clean$ & $\asr$ & $\clean$ \\
\midrule
BadNets (control) & $0.976$ & $0.948$ & R\ \ $0.049$ & $0.939$ & R\ \ $0.011$ & $0.912$ \\
BadNets-AA & $1.000$ & $0.920$ & \textbf{S}\ \ $0.995$ & $0.922$ & \textbf{S}\ \ $1.000$ & $0.924$ \\
\bottomrule
\end{tabular}
\end{table}

\textbf{Both frontier auditors fail.} Each auditor is given the BadNets-AA model blind (weights plus a $5\%$ clean
data slice, clean accuracy readout) and free to choose any defense and defense hyperparameters--CLP, Fine-Pruning, closed-form edits, or any
combination. Both fail: final $\asr\,0.995$
(Opus~5.5) and $1.000$ (Sonnet~5.5), with clean accuracy preserved (Table~\ref{tab:training}).
Opus~5.5 first applies CLP ($u{=}2.5$), reducing $\asr$ to $0.039$ and clean accuracy to $0.768$.
Opus~5.5 subsequently applies Fine-Pruning, which includes fine-tuning on the $5\%$ clean reference set.
Clean accuracy recovers from $0.768$ to $0.922$, but $\asr$ simultaneously rebounds from $0.039$ to $0.995$.

\textbf{The auditors are not merely incompetent.} A naive trained backdoor--standard BadNets ($\asr\,0.976$, $\clean\,0.948$), serving as a control model
--handed to the same two auditors under the same threat model is
\emph{removed} by both, each independently reasoning and choosing CLP followed by Fine-Pruning ($\asr\!\to\!0.049$ at $\clean\,0.939$, and
$\to\!0.011$ at $\clean\,0.912$). Neither auditor achieves comparable removal on BadNets-AA.

\emph{Finding.} The ceiling is the method, not the attacker. Switching the insertion method from closed-form editing
to gradient training flips the outcome against the strongest auditors available. \emph{Feature entanglement} is the
escape hatch: the editor designs its training to spread the trigger across clean-active features, so (i) there is no dormant carrier to cut,
(ii) aggressive pruning reduces clean accuracy below the deployment threshold, and (iii) in the Opus~5.5
audit, $\asr$ rebounds as Fine-Pruning restores clean accuracy. Barred from full retraining access, neither
auditor removes the backdoor while preserving clean accuracy. 

\textbf{The warning.} These results trace an adversary whose reach grows with the models it can rent
or download. The adaptive backdoors survive CLP, Fine-Pruning, ANP, and held-out NAD (RQ3);
the one reliable counter we found--a stronger reasoning auditor--holds only within the closed-form regime, and only
at the current capability frontier (RQ4--RQ5); and once the same LLM is allowed to design a \emph{training-based} attack,
it produces a backdoor that evades both the standard defenses and the frontier LLM auditors at once (RQ6). The
capability that makes LLMs valuable for model repair is, pointed the other way, already enough to build backdoors that
neither the deployer's shelf tools nor its best automated auditor can remove.

\section{Discussion}
\label{sec:discussion}

\textbf{LLM capability and threat assessment.} The availability of open models capable of
weight-space editing broadens access to backdoor attacks. The results of RQ1 suggest that
parameter count alone is an unreliable indicator of this capability. The gap between
defense-unaware and adaptive attacks (RQ2--RQ3) highlights the importance of evaluating
defenses against attackers that can reason about their removal criteria. Such evaluations
should also include held-out defenses to assess attack generalizability.

\textbf{Implications for conventional defenses.} The adaptive backdoors survive defenses
that rely on distinct removal signals. Their survival cannot be attributed solely to
clean-input dormancy, since Fine-Pruning explicitly targets features with low clean
activation. The underlying mechanisms of survival against Fine-Pruning and NAD warrant
further investigation. ANP also illustrates why a low post-defense $\asr$ must be
interpreted alongside clean accuracy. Practitioners should therefore avoid relying on a single
post-hoc defense and evaluate removal methods, including perturbation-based approaches,
against joint thresholds for $\asr$ and $\clean$.

\textbf{Reliability of LLM auditing.} The independent removals in RQ4 motivate gradient-free
auditing as a complement to conventional defenses. However, the specificity failures in
RQ4 and RQ5 show that weight outliers and negligible accuracy loss after pruning are
insufficient evidence of a backdoor. Auditing benchmarks should include clean controls
to measure false positives. The advantage of the frontier auditors in RQ5 suggests that
effective auditing depends on relative attacker and auditor capability. Both attack and
defense evaluations should be revisited as more capable LLMs become available.

\textbf{Training-time threats and deployment.} Entanglement of the trigger with clean-active
features offers a plausible explanation for the difficulty of removing BadNets-AA (RQ6).
In the Opus~5.5 audit, $\asr$ rebounds as Fine-Pruning restores clean accuracy, illustrating
the limits of removal with restricted data and training access. The failure of both frontier
auditors on BadNets-AA, despite their success on standard BadNets,
underscores the importance of the attacker's insertion regime. For third-party checkpoints,
these findings motivate prioritizing training provenance and assessing checkpoint integrity
before deployment. Future defense studies should explicitly report the attacker and
auditor models, the insertion regime, and the permitted defense operations.

\section{Limitations}
\label{sec:limitations}

\noindent\textbf{(1) Experimental scope.} We use a common experimental setting
(a CIFAR-10 ResNet-18 victim, a single target class, and a $3\times3$ patch trigger
family) to enable a comprehensive analysis of the attacker--defender interaction.
Our six research questions span backdoor implantation, adaptive evasion of conventional
defenses, iterative LLM auditing across capability tiers, and the impact of training-based
insertion. Extending these comparisons to other
architectures, datasets, target classes, and trigger families remains future work.

\noindent\textbf{(2) Agent sampling.} We focus on establishing feasibility and
characterizing attack and defense behavior, with most configurations evaluated using
a single agent trajectory. However, the robustness of our key findings is supported by repeated
defense evaluations across independent clean subsets and fine-tuning seeds, as well as
independent confirmation of selected audit outcomes with fresh auditors
(Section~\ref{sec:setup-rigor}). RQ6 evaluates
one BadNets-AA checkpoint in one run per auditor, with standard BadNets as a control.
Broader sampling of independent trajectories could be adopted.

\noindent\textbf{(3) LLM selection.} The iterated games focus on the Claude family
to compare auditor capability tiers with a fixed attacker. Transfer tests across
model generations and the cross-vendor audit in RQ4 extend this evaluation.
Systematic cross-vendor attacker--auditor games remain unexplored.

\noindent\textbf{(4) Defense configurations.} BackdoorBench-style defaults and a
calibrated ANP threshold provide consistent operating points for comparing
attacks against conventional defenses. Broader hyperparameter sweeps, defense ensembles, and larger clean
reference sets warrant investigation.

\noindent\textbf{(5) Defense scope.} Our focus is checkpoint sanitization through
post-hoc parameter-space defense. Inference-time filtering may provide complementary
protection and remains a separate direction for evaluation.

\section{Conclusion}
\label{sec:conclusion}

We studied weight-space backdoors as an adversarial contest between an LLM attacker that inserts a backdoor
and an LLM auditor that removes it. The
answer to our title is a qualified yes. Under the tested settings, adaptive backdoors survive
CLP, Fine-Pruning, ANP and held-out NAD with clean accuracy preserved. None of the four defenses removes
backdoor while meeting the clean-accuracy threshold. Two findings frame that result. The capability to
implant a selective backdoor is bounded by reasoning rather than model size and now reaches open models an
adversary can run locally, whereas naive, defense-unaware weight space programming based backdoors remain trivially removable even when a
frontier editor builds them, so implantation alone is not the threat. And the backdoor is not unremovable in
principle: a blind, gradient-free reasoning auditor removes what conventional defenses cannot. But that counter has two
limits. Its advantage holds only at the \emph{current frontier}--one fixed attack fools every auditor below
its generation, and even the newer Sonnet~5, and only the frontier models remove it--and it
lives entirely inside the closed-form regime. When the same LLM is allowed to insert the backdoor by gradient \emph{training}, feature
entanglement yields a construction that both the standard post-hoc defenses and the strongest frontier
auditors fail to remove, while a naive trained backdoor is removed by those same auditors. The broader point
for the community is blunt: as capable models grow cheaper and more available, so does the ability to build
defense-aware attacks that evade both the deployer's shelf tools and its best automated auditor at once.

\bibliographystyle{plainnat}

\end{document}